\documentclass[11pt,letterpaper]{article}
\usepackage[utf8]{inputenc}
\usepackage[margin=1in]{geometry}
\usepackage{amsmath, amssymb, amsfonts}
\usepackage{graphicx}
\usepackage{amsthm}
\usepackage{enumitem}
\usepackage{bm}
\usepackage{color}
\theoremstyle{plain}
\newtheorem{theorem}{Theorem}[section]
\newtheorem{lemma}[theorem]{Lemma}

\theoremstyle{definition}

\makeatletter
\@addtoreset{equation}{section}

\usepackage[hidelinks]{hyperref}

\makeatother

\newcommand{\R}{\mathbb R}
\newcommand{\Q}{\mathbb Q}
\newcommand{\Z}{\mathbb Z}
\newcommand{\lo}{\mathbf 0}
\newcommand{\hi}{\mathbf 1}
\newcommand{\D}{{P_L}}
\newcommand{\A}{{P_f}}
\newcommand{\norm}[1]{\lVert #1\rVert}

\title{A Polynomial Time Algorithm for Minimizing  Submodular Functions on Modular Lattices}
\author{Ryuhei Mizutani\thanks{Faculty of Engineering, Tokyo University of Agriculture and Technology, Tokyo, 184-8588, Japan. E-mail: \texttt{mizutani@go.tuat.ac.jp}}}

\begin{document}
\maketitle

\begin{abstract}
In this paper, we consider the minimization problem of submodular functions on products of modular lattices.
We present a  strongly polynomial time algorithm for this problem, extending the result by Fujishige et al. on polynomial solvability of minimizing submodular functions on diamonds.
Our algorithm combines the ellipsoid method of Gr\"{o}tschel, Lov{\'{a}}sz, and Schrijver and a subroutine to construct an appropriate chain and the corresponding greedy vector in a submodular polyhedron.
The key observation is that at least one of polynomially many such chains constructed by our algorithm contains a minimizer of a submodular function.
\end{abstract}

\section{Introduction}
Let $V$ be a finite set.
A set function $f:2^V\to\Q$ is called \emph{submodular} if
\[
 f(X)+f(Y)\ge f(X\cap Y)+f(X\cup Y)
\]
holds for every $X,Y\subseteq V$.
In the submodular function minimization problem (SFM), we are given an evaluation oracle of $f$, and the task is to find a subset $X\subseteq V$ minimizing $f(X)$.
Here, an evaluation oracle computes $f(X)$ for any given $X\subseteq V$.
The first polynomial time algorithm for SFM was given by Gr\"{o}tschel, Lov{\'{a}}sz, and Schrijver \cite{GrotschelLovaszSchrijver1981} with the aid of the ellipsoid method.
The first combinatorial strongly polynomial time algorithms were obtained much later by Iwata, Fleischer, and Fujishige \cite{IwataFleischerFujishige2001} and by Schrijver \cite{Schrijver2000}.
For additional improvements in running time, refer to e.g. \cite{DadushVeghZambelli2018,EneNguyen2026,JiangLeeSongZhang2024,LeeSidfordWong2015,Orlin2007}.

In this paper, we consider a more general class of submodular functions.
Let $L$ be a finite lattice with meet $\wedge $ and join $\vee$.
A function $f:L\to\Q$ on $L$ is called \emph{submodular} if
\[
 f(x)+f(y)\ge f(x\wedge y)+f(x\vee y)
\]
for every $x,y\in L$.
If $L$ is a distributive lattice, then $L$ is identified with some ring family \cite{Birkhoff1967}, and $f$ can be minimized in polynomial time using algorithms for ordinary SFM~\cite{IwataFleischerFujishige2001,Schrijver2000}.
In this paper, we consider submodular functions on a more general class of lattices.
A lattice $L$ is called \emph{modular} if 
$x\vee(y\wedge t)=(x\vee y)\wedge t$ holds for every $x,y,t\in L$ with $x\preceq t$.
An example of submodular functions on modular lattices arises in the extension of the Dulmage–Mendelsohn decomposition of generic matrices to generic partitioned matrices \cite{ItoIwataMurota1994}.
Another example arises in the computation of noncommutative rank \cite{FranksSomaGoemans2023,HamadaHirai2021}.

Let $L=L_1\times\cdots\times L_n$ be a product of finite modular lattices $L_1,\ldots,L_n$.
In this paper, we consider the minimization problem of a submodular function $f:L\to \mathbb{Q}$ on $L$, which was originally posed by Iwata, Fleischer, and Fujishige~\cite{IwataFleischerFujishige2001}.
An important special case is SFM on diamonds, which are modular lattices of height two.
Kuivinen~\cite{Kuivinen2009} showed that SFM on diamonds can be solved in pseudo-polynomial time.
Subsequently, Fujishige et al.~\cite{FujishigeKiralyMakinoTakazawaTanigawa2022} obtained a weakly polynomial-time algorithm for this problem by combining the ellipsoid method and generalized fractional matroid matching.

In this paper, we extend the result of Fujishige et al. \cite{FujishigeKiralyMakinoTakazawaTanigawa2022} to SFM on products of general modular lattices, and improve the running time to strongly polynomial:

\begin{theorem}\label{th:main}
Let $L=L_1\times\cdots\times L_n$ be a product of finite modular lattices $L_1,\ldots,L_n$.
Let $f:L\to\Q$ be a submodular function on $L$.
Then, a minimizer of $f$ can be computed in a polynomial number of arithmetic operations and function evaluations in $\sum_{i=1}^n |L_i|$.
\end{theorem}

Our algorithm is based on  the ellipsoid method of Gr\"otschel, Lov\'asz, and Schrijver~\cite{GrotschelLovaszSchrijver1981,GrotschelLovaszSchrijver1993}.
In particular, we use the fact that a strong separation oracle yields a polynomial time algorithm for the strong nonemptiness problem via the ellipsoid method.
By this fact, we show that it suffices to find a vector $z$ in a submodular polyhedron of $f$ and an element $x\in L$ such that $\hat{z}^{\top}z\ge f(x)$ for a vector $\hat{z}$ generated by the ellipsoid method.
To find such $z$ and $x$,  we define a greedy vector with respect to a chain in $L$, which is an optimal solution of linear optimization over the submodular polyhedron under a certain condition.
The key observation is that for an appropriate choice of a chain in $L$, the corresponding greedy vector $z$ and a minimizer $x$ of $f$ over that chain satisfy $\hat{z}^{\top}z\ge f(x)$.
By constructing such chains for a sequence of vectors generated by the ellipsoid method, and taking a minimizer of $f$ over the union of such chains, we can obtain a minimizer of $f$.

We note that the strategy of our algorithm is different from those by Fujishige et al. \cite{FujishigeKiralyMakinoTakazawaTanigawa2022} and Kuivinen \cite{Kuivinen2011} for SFM on diamonds.
Indeed, they reduced SFM on diamonds to the corresponding linear programs by the ellipsoid method, which follows the approach of the polynomial time algorithm for SFM by Gr\"{o}tschel, Lov{\'{a}}sz, and Schrijver \cite{GrotschelLovaszSchrijver1981}.
By contrast, our algorithm does not directly solve the linear program over the submodular polyhedron; it constructs chains and the corresponding greedy vectors to find a minimizer of $f$.

\paragraph{Related work.}
Krokhin and Larose \cite{KrokhinLarose2008} considered the minimization problem of submodular functions on general lattices.
They showed that certain lattice operations preserve the polynomial-time solvability of SFM on a lattice in the value oracle model.
As a consequence, they showed that SFM on a product of the copies of the pentagon, a smallest non-distributive lattice, can be reduced to ordinary SFM on a finite set.

Submodular function minimization has also been studied in the valued constraint satisfaction problem (VCSP) model.
Thapper and {\v{Z}}ivn{\'y}~\cite{ThapperZivny2012,ThapperZivny2016}
established a complexity dichotomy for finite-valued CSPs and showed that minimizing a sum of explicitly given submodular functions of constant arity on finite lattices is solvable in polynomial time via the basic linear programming relaxation.
Hirai~\cite{Hirai2016,Hirai2018} introduced submodular functions on finite modular semilattices and established the polynomial-time solvability of the
constant-arity case via the same LP framework.
By contrast, Theorem~\ref{th:main} assumes only evaluation oracle access to the submodular function.
In this model, the tractability of SFM on general lattices remains open.

\paragraph{Organization.}
The rest of this paper is organized as follows.
Section~\ref{sec:prelim} provides some preliminaries for modular lattices and the ellipsoid method.
Section \ref{sec:3} gives a strongly polynomial time algorithm for SFM on modular lattices.
In particular, Section~\ref{sec:greedy} provides a subroutine using the greedy vectors, and  Section~\ref{sec:algorithm} combines this subroutine with the ellipsoid method to obtain the algorithm.

\section{Preliminaries}\label{sec:prelim}

We first introduce several basic notations.
{We denote by $\R$, $\R_+$, $\Q$, $\Z$, and $\Z_+$ the sets of reals, nonnegative reals, rationals, integers,  and nonnegative integers, respectively. {For a positive integer $n$, we use the notation $[n]:=\{1,\ldots,n\}$.} For a finite set $U$, we denote by $\R^U$ the set of real vectors indexed by $U$ (and similarly for $\R_+^U$, $\Z^U$, etc).
For a rational vector $z\in\Q^U$, we denote by $\operatorname{size}(z)$ its encoding length.
For ${z}\in\R^U$, we define $\norm{z}_1:=\sum_{u\in U}|z(u)|$.} For ${z},{z}'\in\R^U$, we use the notation ${z}^\top {z}':=\sum_{u\in U}{z}(u){z}'(u)$.

We sometimes consider an oracle that returns a vector $b\in \mathbb{Q}^U$ for a given vector $a\in \mathbb{Q}^U$.
We assume that the encoding length $\operatorname{size}(b)$ of the output vector $b$ is polynomial in the encoding length $\operatorname{size}(a)$ of the input vector $a$, the input size of the problem if an oracle is given in the problem, and the maximum encoding length of a function value of \(f\) if a function $f$ is given in the problem, unless otherwise stated.

\subsection{Lattices}\label{sec:lattices}

A partially ordered set $(L,\preceq)$ is called a \emph{lattice} if
any two elements $x,y\in L$ have a greatest lower bound $x\wedge y$,
called the \emph{meet}, and a least upper bound $x\vee y$, called the
\emph{join}.
For simplicity, we often denote a lattice $(L,\preceq)$ by $L$.
A lattice $L$ is called \emph{modular} if
\[
 x\vee(y\wedge {t})=(x\vee y)\wedge {t}
\]
holds for all $x,y,{t}\in L$ with $x\preceq {t}$. 
For any $a,b\in L$ with $a\preceq b$, the set
$[a,b]:=\{{x}\in L \mid a\preceq {x}\preceq b\}$ is called an \emph{interval}, and we
define $(a,b]:=[a,b]\setminus\{a\}$.
A \emph{chain} from $c_0$ to $c_\ell$ is a set $C=\{c_0,c_1,\ldots,c_\ell\}$ with $c_0\prec c_1\prec \cdots \prec c_\ell$, and $\ell$ is called the \emph{length} of $C$.
A finite lattice $L$ is called \emph{graded} if all maximal chains in $L$ have the same length. 
Note that for a graded lattice $L$ and $a, b\in L$ with $a\prec b$, all maximal chains in $[a,b]$ have the same length.

Let $L=L_1\times\cdots\times L_n$
be a product of
finite lattices $L_1,\ldots,L_n$.
For any $x=(x_1,\ldots,x_n)\in L$ and $y=(y_1,\ldots,y_n)\in L$, we define $x\preceq y$ if
and only if $x_i\preceq y_i$ for {all $i\in[n]$}. Then, $L$ is a lattice such that for any $x=(x_1,\ldots,x_n)\in L$ and $y=(y_1,\ldots,y_n)\in L$,
\[
 x\wedge y=(x_1\wedge y_1,\ldots,x_n\wedge y_n),\qquad
 x\vee y=(x_1\vee y_1,\ldots,x_n\vee y_n).
\]
In particular, if \(L_1,\ldots,L_n\) are modular, then \(L\) is also modular.
For each $i\in [n]$, we denote the
least and greatest elements of $L_i$ by $0_i$ and $1_i$, and those of $L$ by $\lo$ and $\hi$.
{For each {$i\in[n]$}, we define $L_i^+:=L_i\setminus\{0_i\}$.
Let $V$ be the disjoint union of $L_1^+, \ldots,L_n^+$ and $d:=|V|$.} {For any {vector ${z}\in\R^V$} and any
{$U\subseteq V$},} we denote ${z}({U}):=\sum_{u\in {U}}{z}(u)$. {For each ${z}\in\R^V$ and each
{$i\in[n]$},} we define ${z}_i:L_i\to\R$ by ${z}_i(u):={z}(u)$ for
{every} $u\in L_i^+$ and ${z}_i(0_i):=0$. {For each $x\in L$,} let $\chi_x\in\{0,1\}^V$ be
the characteristic vector of the set
$\{x_i \mid {i\in[n]},\ x_i\ne0_i\}\subseteq V$, which has at most one
element in each $L_i^+$. {For any ${z}\in\R^V$ and $x\in L$, we define
\[
 {z}(x):=\sum_{i=1}^n {z}_i(x_i).
\]}

Let $L$ be a finite lattice. 
The rank function $r:L\to\Z_+$ of $L$ is defined by
\begin{align*}
 r(x):=\max\{|C|-1 \mid C\subseteq[\lo,x]\text{ is a chain}\}
\end{align*} 
for each $x\in L$.
The following lemma is a basic fact for a modular lattice;
see, e.g., \cite[Chapter~II]{Birkhoff1967}.

\begin{lemma}\label{lem:rank}
If $L$ is modular, then $L$ is graded and the rank function $r$ of $L$ satisfies
\[
 r(x)+r(y)=r(x\wedge y)+r(x\vee y)
\]
for every $x,y\in L$.
\end{lemma}
The following lemma is also useful, see, e.g., \cite[Chapter~3]{Stanley2012}.
\begin{lemma}\label{lem:product}
Let $L=L_1\times\cdots\times L_n$ be the product of finite lattices $L_1,\ldots,L_n$.
Let $r$ be the rank function of $L$, and $r_i$ the rank function of $L_i$ for each $i\in [n]$.
Then, we have
\[
 r(x)=\sum_{i=1}^n r_i(x_i)
\]
for every $x\in L$.
\end{lemma}

For a finite lattice $L$, a function $f:L\to\Q$ on $L$ is called \emph{submodular} if
\[
 f(x)+f(y)\ge f(x\wedge y)+f(x\vee y)
\]
holds for all $x,y\in L$.
By setting $f(x):=f(x)-f(\lo)$ for all $x\in L$, we may assume without loss of generality that $f(\lo)=0$. We may also assume that
$|L|\ge2$, since otherwise the only element $\lo$ of $L$ minimizes $f$.

\subsection{Ellipsoid method}\label{sec:ellipsoid-prelim}

In this section, we provide a useful lemma for the ellipsoid method.
For a finite set $U$ and a positive integer $\varphi$, a polyhedron $P\subseteq\R^U$ is said to have \emph{facet complexity} at most
$\varphi$ if there exists a system of rational linear inequalities
defining $P$ such that every inequality in the system has the encoding
length at most $\varphi$.
A \emph{strong separation oracle} for $P$ is an oracle that decides whether $y\in P$  for any given
$y\in\Q^U$, and if not, returns a vector $b\in\Q^U$ such that $b^\top(x-y)<0$ for all $x\in P$.
Gr\"otschel, Lov\'asz, and Schrijver \cite{GrotschelLovaszSchrijver1993} showed the following result on the relationship between strong separation and strong nonemptiness.

\begin{lemma}[Gr\"otschel, Lov\'asz, and Schrijver~{\cite{GrotschelLovaszSchrijver1993}}]\label{th:gls-nonempty}
Let $U$ be a nonempty finite set, and $\varphi$ a positive integer.
Suppose that we are given a strong separation oracle for a polyhedron $P\subseteq\R^U$ of facet complexity at most $\varphi$.
Then, one can decide whether $P$ is empty in a polynomial number of arithmetic operations and oracle calls in $|U|$ and $\varphi$.
\end{lemma}

\section{Algorithm}
\label{sec:3}
In this section, we give a strongly polynomial time algorithm for minimizing a submodular function on a product of modular lattices.
We first provide a subroutine for the ellipsoid method using the greedy algorithm over a submodular polyhedron in Section \ref{sec:greedy}.
Then, we combine the ellipsoid method and the subroutine to obtain a strongly polynomial time algorithm in Section \ref{sec:algorithm}.

\subsection{A subroutine}\label{sec:greedy}
Let
$L=L_1\times\cdots\times L_n$ be a product of finite modular lattices  with $|L|\ge 2$,
and $f:L\to\Q$ a submodular function with $f(\lo)=0$.
As in Section~\ref{sec:lattices}, we define
$L_i^+:=L_i\setminus\{0_i\}$ for {each} $i\in[n]$, and let $V$ be the disjoint union
of $L_1^+,\ldots,L_n^+$.
We define a polyhedron $\D$ as follows:
\[
 \D:=\bigl\{{{z}}\in\R^V_+ \bigm| {{z}}(L_i^+)\le1\ \mathrm{for\ every\ }i\in[n]\bigr\}.
\]
Note that $\chi_x\in\D$ for every $x\in L$, where $\chi_x\in\{0,1\}^V$ is the characteristic vector of $x$, which is defined as $\chi_x(u)=1$ if $x_i=u$ for some $i\in [n]$, and $\chi_x(u)=0$ otherwise.
We also define a polyhedron $\A$ as follows, which is similar to the polyhedron defined by Fujishige and Tanigawa~\cite{FujishigeTanigawa2014} for a transversal submodular function:
\[
 \A:=\bigl\{{{z}}\in\R^V \bigm| {{{z}}(x)}\le f(x)\ \mathrm{for\ every\ }x\in L\bigr\}.
\]
We first give an overview of our algorithm to find a minimizer of $f$.
By using the ellipsoid method, we show that for any given mapping $\psi:\mathbb{Q}^V\to \mathbb{Q}^V$, one can find vectors $\hat{z}^{(1)},\ldots,\hat{z}^{(N)}\in\Q^V$ in polynomial time such that for each $x\in L$, there exists $j\in[N]$ with $\psi(\hat{z}^{(j)})^\top(\chi_x-\hat{z}^{(j)})\ge 0$.
Let $x^*\in L$ be a minimizer of $f$, and $j^*\in [N]$ an integer such that  $\psi(\hat{z}^{(j^*)})^\top(\chi_{x^*}-\hat{z}^{(j^*)})\ge 0$.
If $\psi(\hat{z}^{(j)})\in P_f$ for every $j\in[N]$, and we can find $\hat{x}^{(j)}\in L$ such that $\psi(\hat{z}^{(j)})^\top \hat{z}^{(j)}\ge f(\hat{x}^{(j)})$ for each $j\in [N]$, then we have 
\begin{align*}
f(x^*)\ge \psi(\hat{z}^{(j^*)})(x^*)\ge \psi(\hat{z}^{(j^*)})^\top \hat{z}^{(j^*)}\ge f(\hat{x}^{(j^*)}).
\end{align*}
Since $x^*$ is a minimizer of $f$, this implies that $\hat{x}^{(j^*)}$ is also a minimizer of $f$.
Therefore, it suffices to construct a subroutine that satisfies the following conditions: for any given $\hat{z}\in \mathbb{Q}^V$, 
\begin{enumerate}[label=(\alph*),ref=(\alph*)]
    \item\label{casea} if $\hat{z}\in P_L$, then it constructs $z'\in P_f$ and $\hat{x}\in L$ such that $z'^{\top}\hat{z}\ge f(\hat{x})$.
    \item\label{caseb} if $\hat{z}\notin P_L$, then it constructs $z'\in \mathbb{Q}^V$ such that $z'^{\top}(\chi_x-\hat{z})<0$ for every $x\in L$.
\end{enumerate}
Indeed, by defining $\psi:\mathbb{Q}^V\to \mathbb{Q}^V$ as a mapping that returns $z'$ constructed above for a given $\hat{z}\in \mathbb{Q}^V$, we obtain vectors $\hat{z}^{(1)},\ldots,\hat{z}^{(N')}\in P_L$ and $\hat{z}^{(N'+1)},\ldots,\hat{z}^{(N)}\notin P_L$ by the ellipsoid method such that the minimum value of $f(\hat{x}^{(1)}),\ldots,f(\hat{x}^{(N')})$ is exactly the minimum value of $f$, where $\hat{x}^{(j)}\in L$ is obtained by the subroutine for a given $\hat{z}^{(j)}\in P_L$ for each $j\in [N']$.
In this section, we construct a subroutine that satisfies \ref{casea} and \ref{caseb} for any given $\hat{z}\in \mathbb{Q}^V$.
The details of the ellipsoid method will be given in Section \ref{sec:algorithm}.

We first consider the case when  ${{\hat{z}}}\notin\D$.
Then, we have ${{\hat{z}}}({u})<0$ for some ${u}\in V$, or ${{\hat{z}}}(L_i^+)>1$ for some $i\in[n]$. In the first case, we define $z'\in\Q^V$ by
$z'(u):=-1$ and $z'(v):=0$ for every $v\in V\setminus\{{u}\}$.
Then, for every $x\in L$, we have $z'(x)\le0<-{\hat{z}}(u)=z'^\top{{\hat{z}}}$, as desired.
In the second case, we define $z'\in\Q^V$ by $z'(v):=1$ for every $v\in L_i^+$ and $z'(v):=0$
for every $v\in V\setminus L_i^+$.
Then, for every $x\in L$, we have $z'(x)\le1<{\hat{z}}(L_i^+)=z'^\top\hat{z}$, as desired.
Hence, by setting a subroutine to return  $z'$ defined above, condition \ref{caseb} is satisfied.

In the rest of this section, we consider the case when $\hat{z}\in\D$.
Let $w\in\R^V_+$ be a weight vector.
To find $z'$ and $\hat x$ as in condition \ref{casea}, we consider the following linear program over
$\A$:
\[
 \begin{array}{ll}
 \text{(LP)}\qquad & \text{maximize}\quad {w^\top {{z}}}\\[4pt]
                   & \text{subject to}\quad {{z}}\in\A.
 \end{array}
\]
The dual linear program of (LP) is as follows:
\[
 \begin{array}{ll}
 \text{(DLP)}\qquad & \text{minimize}\quad \displaystyle\sum_{x\in L} f(x)\,y_x\\[12pt]
                    & \text{subject to}\quad y=(y_x)_{x\in L}\in\R^L_+,\quad \displaystyle\sum_{x\in L}y_x\chi_x=w.
 \end{array}
\]
Let $C=\{c_0,\ldots,c_{{\ell}}\}$ be a chain in $L$ with
$\lo=c_0\prec c_1\prec\cdots\prec c_{{\ell}}=\hi$. 
For each $u\in L_i$ and $i\in [n]$, we define $\widehat{u}\in L$ by 
\begin{align*}
\widehat{u}:=(0_1,\ldots,0_{i-1},u,0_{i+1},\ldots,0_n).
\end{align*}
We now define the \emph{greedy vector} ${{z}}^C\in\R^V$ \emph{with respect to} $C$ by
\begin{equation}\label{eq:greedy}
 {{z}}_i^C(u):=\sum_{{\substack{j\in [\ell]:\\ (c_{j-1})_i\prec (c_{j})_i}}}\bigl(f(c_{j-1}\vee(\widehat{u}\wedge c_j))-f(c_{j-1})\bigr)
\end{equation}
for each $u\in L_i^+$ and $i\in [n]$.
The greedy vector defined above is an extension of that for ordinary submodular functions on a finite set by Edmonds \cite{Edmonds1970}, and is also similar to that for submodular functions on diamonds by Kuivinen \cite{Kuivinen2011}.
We first show that $z^C$ is an optimal solution of (LP) if $w$ is represented as 
\begin{equation}\label{eq:chain}
 w=\sum_{j=0}^{{\ell}}\beta_j \chi_{c_j}
\end{equation}
for some $\beta_0,\ldots,\beta_\ell\ge 0$.
Then, we show that for some chain $C=\{c_0,\ldots,c_\ell\}$ and $j\in \{0,\ldots,\ell\}$, it holds that $\hat{z}^{\top}z^C\ge f(c_j)$, which implies that condition \ref{casea} holds for $z'=z^C$ and $\hat{x}=c_j$.

Suppose that $w$ is represented as (\ref{eq:chain}) for some $\beta_0,\ldots,\beta_\ell\ge 0$.
To prove that $z^C$ is an optimal solution of (LP), we introduce some definitions.
For a chain $C=\{c_0,\ldots,c_{{\ell}}\}$ in $L$ with
$\lo=c_0\prec c_1\prec\cdots\prec c_{{\ell}}=\hi$, we call $C$ \emph{step-like} if the following condition holds: for each $j\in [\ell]$, there exists a unique $i\in [n]$ such that $(c_{j-1})_i\prec (c_j)_i$.
We may assume that $C$ in (\ref{eq:chain}) is step-like, since if $w$ is represented as (\ref{eq:chain}) with a chain $C$ that is not step-like, then by inserting some elements of $L$ to $C$ with coefficients $0$ until $C$ becomes step-like, we obtain a step-like chain $C'$ and coefficients $\beta'_0,\ldots, \beta'_{\ell'}$ satisfying (\ref{eq:chain}).
Hence, in what follows, we consider the case when $C$ in (\ref{eq:chain}) is step-like.
We say that a vector ${{z}}\in\A$ is \emph{tight} on $C$ if
${{{z}}(c_j)}=f(c_j)$ {for all $j=0,\ldots,{\ell}$.
By complementary slackness, if ${{z}}\in\A$ is tight on $C$, then $z$ and $y\in \mathbb{R}_+^L$ defined as $y_{c_j}:=\beta_j$ for each 
$j=0,\ldots,{\ell}$ and $y_x:=0$ for every $x\in L\setminus C$ are optimal solutions of (LP) and (DLP), respectively.
We are now ready to prove the following:
\begin{lemma}\label{lem:greedy}
Let $C=\{c_0,\ldots,c_\ell\}$ be a step-like chain in $L$ with
$\lo=c_0\prec c_1\prec\cdots\prec c_{{\ell}}=\hi$.
Suppose that $w$ is represented as (\ref{eq:chain}) for some $\beta_0,\ldots,\beta_\ell\ge 0$.
Then, the greedy vector ${{z}}^C$ is an optimal solution of \textup{(LP)}.
\end{lemma}

\begin{proof}
By complementary slackness, it suffices to show that $z^C\in \A$ and $z^C$ is tight on $C$.
We first show that $z^C\in \A$.
Take any $x\in L$.
Then, by the submodularity of $f$ we have
\begin{align*}
&{{{z}}^C(x)}=\sum_{i=1}^n {{z}}_i^C(x_i)
 =\sum_{i=1}^n \sum_{{\substack{j\in [\ell]:\\ (c_{j-1})_i\prec (c_{j})_i}}}\bigl(f(c_{j-1}\vee(\widehat{x_i}\wedge c_j))-f(c_{j-1})\bigr)\\&\le\sum_{i=1}^n \sum_{{\substack{j\in [\ell]:\\ (c_{j-1})_i\prec (c_{j})_i}}}\bigl(f(x\wedge c_j)-f(x\wedge c_{j-1})\bigr)\\&=\sum_{j=1}^{{\ell}}\bigl(f(x\wedge c_j)-f(x\wedge c_{j-1})\bigr)=f(x).
\end{align*}
Hence{,} we obtain ${{z}}^C\in\A$.

We next show that $z^C$ is tight on $C$.
Take any $j\in \{0,\ldots,\ell\}$.
Then, for each $i\in [n]$ and $k\in [\ell]$ with $(c_{k-1})_i\prec (c_k)_i$ we have
\begin{align*}
c_{k-1}\vee(\widehat{(c_j)_i}\wedge c_k)
=c_{k-1}\vee(c_j\wedge c_k)=\begin{cases}
c_k & (k\le j),\\
c_{k-1} & (k>j).
\end{cases}
\end{align*}
Hence, we have
\begin{align*}
&{{{z}}^C(c_j)}=\sum_{i=1}^n {{z}}_i^C((c_j)_i)
 =\sum_{i=1}^n \sum_{{\substack{k\in [\ell]:\\ (c_{k-1})_i\prec (c_{k})_i}}}\bigl(f(c_{k-1}\vee(\widehat{(c_j)_i}\wedge c_k))-f(c_{k-1})\bigr)\\&=\sum_{i=1}^n \sum_{{\substack{1\le k\le j:\\ (c_{k-1})_i\prec (c_{k})_i}}}\bigl(f(c_{k-1}\vee(\widehat{(c_j)_i}\wedge c_k))-f(c_{k-1})\bigr)\\&+\sum_{i=1}^n \sum_{{\substack{j+1\le k\le \ell:\\ (c_{k-1})_i\prec (c_{k})_i}}}\bigl(f(c_{k-1}\vee(\widehat{(c_j)_i}\wedge c_k))-f(c_{k-1})\bigr)\\&=\sum_{i=1}^n \sum_{{\substack{1\le k\le j:\\ (c_{k-1})_i\prec (c_{k})_i}}}\bigl(f(c_k)-f(c_{k-1})\bigr)=\sum_{{\substack{1\le k\le j}}}\bigl(f(c_k)-f(c_{k-1})\bigr)=f(c_j).
\end{align*}
\end{proof}

Take a step-like chain $C=\{c_0,\ldots,c_\ell\}$ in $L$ with $\lo=c_0\prec c_1\prec\cdots\prec c_{{\ell}}=\hi$ and $\beta_0,\ldots,\beta_{{\ell}}\ge0$ with $\sum_{j=0}^\ell \beta_j\le 1$.
Then, since $\min_{j\in \{0,\ldots,\ell\}}f(c_j)\le f(\lo)=0$, we have 
\begin{align*}
\sum_{j=0}^{{\ell}}\beta_j f(c_j)\ge \sum_{j=0}^{{\ell}}\beta_j \min_{k\in \{0,\ldots,\ell\}}f(c_k)\ge \min_{k\in \{0,\ldots,\ell\}}f(c_k).
\end{align*}
Hence, if we have
\begin{equation}
\label{eq:compare}
 {\hat{z}^\top {z}}^C\ \ge\sum_{j=0}^{{\ell}}\beta_j f(c_j),
\end{equation}
then condition \ref{casea} holds for $z'=z^C$ and $\hat{x}\in \arg\min_{x\in C}f(x)$.
Hence, it suffices to find such a chain $C$ and $\beta_0,\ldots,\beta_\ell$ satisfying \eqref{eq:compare}.

Take any step-like chain $C=\{c_0,\ldots,c_\ell\}$ in $L$ with $\lo=c_0\prec c_1\prec\cdots\prec c_{{\ell}}=\hi$ and any $\beta_0,\ldots,\beta_{{\ell}}\ge0$ with $\sum_{j=0}^\ell \beta_j\le 1$.
Then, we have
\begin{align}\label{eq:zz}
 \hat{z}^{\top}z^C
 &=\sum_{i=1}^n\sum_{u\in L_i^+}\hat{z}(u)z_i^C(u)
  =\sum_{i=1}^n\sum_{u\in L_i^+}\sum_{\substack{j\in [\ell]:\\ (c_{j-1})_i\prec (c_{j})_i}}\hat{z}(u)\bigl(f(c_{j-1}\vee(\widehat{u}\wedge c_j))-f(c_{j-1})\bigr)\notag\\
 &=\sum_{j=1}^\ell \sum_{\substack{i\in [n]:\\ (c_{j-1})_i\prec (c_{j})_i}}\sum_{u\in L_i^+}\hat{z}(u)\bigl(f(c_{j-1}\vee(\widehat{u}\wedge c_j))-f(c_{j-1})\bigr).
\end{align}
For each $j=0,\ldots,\ell$, define $\lambda_j:=\sum_{j'=j}^{\ell}\beta_{j'}$.
Then, since $f(c_0)=f(\lo)=0$, we have
\begin{align}
\label{eq:bf}
\sum_{j=0}^\ell \beta_jf(c_j)=\sum_{j=1}^\ell \lambda_j\bigl(f(c_j)-f(c_{j-1})\bigr).
\end{align}
Hence, by \eqref{eq:zz} and \eqref{eq:bf}, the inequality \eqref{eq:compare}
holds if for each $j\in [\ell]$ and the unique $i\in [n]$ with $(c_{j-1})_i\prec (c_{j})_i$, the following inequality holds:
\begin{align}
\label{eq:target}
\sum_{u\in L_i^+}\hat{z}(u)\bigl(f(c_{j-1}\vee(\widehat{u}\wedge c_j))-f(c_{j-1})\bigr)\ge \lambda_j\bigl(f(c_j)-f(c_{j-1})\bigr).
\end{align}
In addition, for any $\lambda_0,\ldots,\lambda_\ell$ with $0\le\lambda_\ell\le\lambda_{\ell-1}\le\cdots\le\lambda_0\le 1$, by setting $\beta_j:=\lambda_j-\lambda_{j+1}$ for each $j\in\{0,\ldots,\ell-1\}$ and $\beta_\ell:=\lambda_\ell$, we have $\beta_0,\ldots,\beta_\ell\ge0$,  $\sum_{j=0}^\ell\beta_j=\lambda_0\le 1$, and $\sum_{j'=j}^\ell\beta_{j'}=\lambda_j$ for all $j\in\{0,\ldots,\ell\}$.
Hence, it suffices to find a step-like chain $C=\{c_0,\ldots,c_\ell\}$ with $\lo= c_0\prec c_1\prec \cdots \prec c_\ell=\hi$ and $\lambda_0,\ldots,\lambda_\ell$ with $0\le \lambda_\ell\le \lambda_{\ell-1}\le \cdots \le \lambda_0\le 1$ such that \eqref{eq:target} holds for each $j\in [\ell]$ and $i\in [n]$ with $(c_{j-1})_i\prec (c_{j})_i$.

To construct such a chain $C$ and $\lambda_0,\ldots,\lambda_\ell$, we introduce some definitions.
Recall that $r:L\to\Z_+$ and $r_i:L_i\to\Z_+$ denote the rank functions of $L$ and $L_i$ for each $i\in[n]$, respectively.
Define a function $p:L\to \R$ by
\begin{align*}
p(x):=\sum_{i\in[n]}\sum_{u\in L_i^+}{{\hat{z}}}(u)\,r_i(u\wedge x_i)
\end{align*}
for every $x\in L$.
We now construct a step-like chain $C=\{c_0,\ldots,c_\ell\}$ iteratively as follows.
Define $c_0:=\lo$.
For each $j\ge 1$, we define $c_j$ as an element $x\in L$ that maximizes
\begin{equation}\label{eq:ratio}
 \frac{p(x)-p(c_{j-1})}{r(x)-r(c_{j-1})}
\end{equation}
among all $x\in L$ such that $x\succ c_{j-1}$ and there exists a unique $i\in [n]$ with $x_i\succ (c_{j-1})_i$.
If $c_\ell=\hi$ for some $\ell\ge 1$, then we stop defining $c_j$ for $j\ge \ell+1$ and set $C:=\{c_0,\ldots,c_\ell\}$.
Next, for each $j\in \{0,\ldots,\ell\}$, we define $\lambda_j$ as follows:
\begin{align*}
    \lambda_j:=\begin{cases}
        \dfrac{p(c_j)-p(c_{j-1})}{r(c_j)-r(c_{j-1})}
        & \text{if } j\ge 1,\\[2mm]
        1 & \text{if } j=0.
    \end{cases}
\end{align*}
Note that if $\hat{z}$ is represented as $\hat{z}=\sum_{j=0}^\ell\beta_j\chi_{c_j}$for some $\beta_0,\ldots,\beta_\ell\ge 0$, then it holds that $\beta_j=\lambda_j-\lambda_{j+1}$ for each $j\in [\ell]$ and $\beta_\ell=\lambda_\ell$.
Hence, the above construction of $C$ and $\lambda_0,\ldots,\lambda_\ell$ is an extension of the greedy algorithm in Lemma \ref{lem:greedy}.

We now show that $C$ and $\lambda_0,\ldots,\lambda_\ell$ defined above satisfy the following desired conditions:
\begin{enumerate}[label=(\arabic*)]
    \item\label{cond1} $C=\{c_0,\ldots,c_\ell\}$ is a step-like chain with $\lo= c_0\prec c_1\prec \cdots \prec c_\ell=\hi$. 
    \item\label{cond2} $0\le \lambda_\ell\le \lambda_{\ell-1}\le \cdots \le \lambda_0\le 1$.
    \item\label{cond3} \eqref{eq:target} holds for each $j\in [\ell]$ and $i\in [n]$ with $(c_{j-1})_i\prec (c_{j})_i$.
\end{enumerate} 
It is clear from the construction of $C$ that condition~\ref{cond1} holds.
Since $\lambda_0=1$ by the definition, condition~\ref{cond2} follows from the following lemma:

\begin{lemma}\label{lem:monotone}
We have $0\le \lambda_\ell\le \lambda_{\ell-1}\le \cdots \le \lambda_1\le 1$.
\end{lemma}

\begin{proof}
We first show that $0\le\lambda_j\le 1$ for every $j\in[\ell]$.
Fix $j\in[\ell]$, and let $i\in[n]$ be the unique coordinate with
$(c_{j-1})_i\prec (c_j)_i$.
By the definition of $p$, we have
\[
 p(c_j)-p(c_{j-1})
 =\sum_{u\in L_i^+}\hat{z}(u)\bigl(r_i(u\wedge (c_j)_i)-r_i(u\wedge (c_{j-1})_i)\bigr).
\]
For each $u\in L_i^+$, since $(c_{j-1})_i\prec (c_j)_i$, we have
$(u\wedge (c_j)_i)\wedge (c_{j-1})_i=u\wedge (c_{j-1})_i$.
By Lemmas~\ref{lem:rank} and~\ref{lem:product}, it follows that
\begin{align*}
 r_i(u\wedge (c_j)_i)-r_i(u\wedge (c_{j-1})_i)
 &=r_i\bigl((c_{j-1})_i\vee(u\wedge (c_j)_i)\bigr)-r_i((c_{j-1})_i)\\
 &=r\bigl(c_{j-1}\vee(\widehat{u}\wedge c_j)\bigr)-r(c_{j-1}),
\end{align*}
and hence
\begin{equation}\label{eq:pdiff}
 p(c_j)-p(c_{j-1})
 =\sum_{u\in L_i^+}\hat{z}(u)\bigl(r(c_{j-1}\vee(\widehat{u}\wedge c_j))-r(c_{j-1})\bigr).
\end{equation}
Since $c_{j-1}\preceq c_{j-1}\vee(\widehat{u}\wedge c_j)\preceq c_j$, we have
$0\le r(c_{j-1}\vee(\widehat{u}\wedge c_j))-r(c_{j-1})\le r(c_j)-r(c_{j-1})$
for every $u\in L_i^+$.
Since $\hat{z}\in\D$, we have $\hat{z}(u)\ge0$ for all $u\in L_i^+$ and
$\hat{z}(L_i^+)\le 1$. Therefore, \eqref{eq:pdiff} implies
$0\le p(c_j)-p(c_{j-1})\le r(c_j)-r(c_{j-1})$, and thus
$0\le\lambda_j\le 1$.

It remains to show that $\lambda_{j+1}\le\lambda_j$ for every $j\in[\ell-1]$.
Fix $j\in[\ell-1]$. 
Let $i\in[n]$ be the unique coordinate with
$(c_{j-1})_i\prec (c_j)_i$, and let $k\in[n]$ be the unique coordinate with
$(c_j)_k\prec (c_{j+1})_k$.

We first consider the case when $k\ne i$. Let $x\in L$ be obtained from $c_{j-1}$ by
replacing its $k$-th coordinate with $(c_{j+1})_k$.
Since $k\ne i$, we have $(c_{j-1})_k=(c_j)_k\prec (c_{j+1})_k=x_k$ and $(c_{j-1})_s=x_s$ for every $s\in [n]\setminus \{k\}$.
Hence, by the definition of $c_j$, we have
\begin{align}
\label{ineq:knei1}
\frac{p(x)-p(c_{j-1})}{r(x)-r(c_{j-1})}
 \le\frac{p(c_j)-p(c_{j-1})}{r(c_j)-r(c_{j-1})}.
\end{align}
By the definition of $p$, we also have
\begin{align}
\label{ineq:knei2}
&p(x)-p(c_{j-1})=\sum_{u\in L_k^+}{{\hat{z}}}(u)(r_k(u\wedge x_k)-r_k(u\wedge (c_{j-1})_k))\notag\\&=\sum_{u\in L_k^+}{{\hat{z}}}(u)(r_k(u\wedge (c_{j+1})_k)-r_k(u\wedge (c_{j})_k))=p(c_{j+1})-p(c_j).
\end{align}
By Lemma \ref{lem:product}, we have
\begin{align}
\label{ineq:inek3}
r(x)-r(c_{j-1})=r_k(x_k)-r_k((c_{j-1})_k)=r_k((c_{j+1})_k)-r_k((c_{j})_k)=r(c_{j+1})-r(c_j).
\end{align} 
Hence, by (\ref{ineq:knei1}), (\ref{ineq:knei2}), and (\ref{ineq:inek3}) we obtain
\[
 \lambda_{j+1}
 =\frac{p(c_{j+1})-p(c_j)}{r(c_{j+1})-r(c_j)}
 =\frac{p(x)-p(c_{j-1})}{r(x)-r(c_{j-1})}
 \le\frac{p(c_j)-p(c_{j-1})}{r(c_j)-r(c_{j-1})}
 =\lambda_j.
\]

We next consider the case when $k=i$.
In this case, we have $(c_{j-1})_i\prec (c_j)_i\prec (c_{j+1})_i$ and
$(c_{j-1})_s=(c_j)_s=(c_{j+1})_s$ for all $s\in[n]\setminus\{i\}$.
Hence, by the definition of $c_j$, we have
\begin{align}
\label{ineq:ik1}
 \frac{p(c_{j+1})-p(c_{j-1})}{r(c_{j+1})-r(c_{j-1})}\le\frac{p(c_{j})-p(c_{j-1})}{r(c_{j})-r(c_{j-1})}=\lambda_j.
\end{align}
We also have
\begin{align}
\label{ineq:ik2}
 \frac{p(c_{j+1})-p(c_{j-1})}{r(c_{j+1})-r(c_{j-1})}
 =\frac{\bigl(r(c_j)-r(c_{j-1})\bigr)\lambda_j+\bigl(r(c_{j+1})-r(c_j)\bigr)\lambda_{j+1}}
       {\bigl(r(c_j)-r(c_{j-1})\bigr)+\bigl(r(c_{j+1})-r(c_j)\bigr)}.
\end{align}
Combining (\ref{ineq:ik1}) and (\ref{ineq:ik2}), we obtain $\lambda_{j+1}\le\lambda_j$, which completes the proof.
\end{proof}

We now turn to condition~\ref{cond3}.
To prove condition~\ref{cond3}, we first prepare the following lemma: 

\begin{lemma}\label{lem:interval}
Let $a,b\in L$ with $a\preceq b$.
Let $\mu\in \R_+^{[a,b]}$ be a vector such that
$\sum_{x\in[a,b]}\mu_x=1$.
Suppose that for some $\lambda\in[0,1]$, we have
\begin{equation}\label{eq:rankineq}
 \sum_{x\in[a,b]}\mu_x\bigl(r(x\vee t)-r(t)\bigr)\ge\lambda\bigl(r(b)-r(t)\bigr)
\end{equation}
for every $t\in[a,b]$, and (\ref{eq:rankineq}) holds with equality for $t=a$.
Then, we have
\begin{equation}\label{eq:interval_goal}
 \sum_{x\in[a,b]}\mu_xf(x)\ge (1-\lambda)f(a)+\lambda f(b).
\end{equation}
\end{lemma}

\begin{proof}
We first reduce the lemma to the case when $a$ is a minimizer of $f$ over $[a,b]$.
Since $x\vee a=x$ for every $x\in[a,b]$ and $\sum_{x\in[a,b]}\mu_x=1$,
equality in \eqref{eq:rankineq} for $t=a$ is equivalent to
\begin{align}
\label{eq:lambda}
 \sum_{x\in[a,b]}\mu_x r(x)=(1-\lambda)r(a)+\lambda r(b).
\end{align}
For a positive constant $M$, define $\tilde{f}:[a,b]\to\R$ by
$\tilde{f}(x):=f(x)+Mr(x)$ for every $x\in[a,b]$.
Since $r$ is submodular by Lemma~\ref{lem:rank}, $\tilde{f}$ is also submodular on $[a,b]$.
Moreover, by (\ref{eq:lambda}) we have
\[
 \sum_{x\in[a,b]}\mu_x\tilde{f}(x)-\bigl((1-\lambda)\tilde{f}(a)+\lambda\tilde{f}(b)\bigr)
 =\sum_{x\in[a,b]}\mu_x f(x)-\bigl((1-\lambda)f(a)+\lambda f(b)\bigr).
\]
Since $r(x)-r(a)\ge 1$ for every $x\in(a,b]$, by choosing $M$ sufficiently large we have $\tilde{f}(x)\ge\tilde{f}(a)$ for all $x\in[a,b]$, i.e., $a$ is a minimizer of $\tilde{f}$.
Therefore, we may assume that $a$ is a minimizer of $f$ over $[a,b]$.

We now prove the lemma under the assumption that $a$ is a minimizer of $f$ over $[a,b]$, without assuming equality in \eqref{eq:rankineq} for $t=a$.
The proof is based on induction on $r(b)-r(a)$.
If $r(b)-r(a)=0$, then $a=b$, which implies that $[a,b]=\{a\}$, $\mu_a=1$, and both sides of
\eqref{eq:interval_goal} are equal to $f(a)$, as desired.

Consider the case when $r(b)-r(a)\ge 1$.
Define
\[
 \alpha:=\min_{x\in(a,b]}\frac{f(x)-f(a)}{r(x)-r(a)},
\]
and let $a'\in(a,b]$ be an element attaining the minimum value.
Define
$g:[a,b]\to\R$ by
\[
 g(x):=f(x)-f(a)-\alpha\bigl(r(x)-r(a)\bigr)
\]
for every $x\in[a,b]$.
Since $r$ is modular, we have the following conditions:
\begin{enumerate}[label=(\roman*)]
 \item\label{cond:g1} $g$ is submodular on $[a,b]$.
 \item\label{cond:g2} $g(x)\ge 0$ for all $x\in[a,b]$, and $g(a)=g(a')=0$.
 \item\label{cond:g3} $g(x)\ge g(x\vee a')$ for every $x\in[a,b]$.
\end{enumerate}
Condition~\ref{cond:g3} holds since $x\wedge a'\in[a,b]$
and hence
\[
 g(x)=g(x)+g(a')\ge g(x\wedge a')+g(x\vee a')\ge g(x\vee a').
\]
We next define $\mu'\in\R_+^{[a',b]}$ on the smaller interval $[a',b]$ by
\[
 \mu'_y:=\sum_{\substack{x\in[a,b]:\\ x\vee a'=y}}\mu_x
\]
for every $y\in[a',b]$.
Then, for any function $h:[a',b]\to\R$, we have
\begin{equation}\label{eq:pushforward}
 \sum_{y\in[a',b]}\mu'_y h(y)
 =\sum_{x\in[a,b]}\mu_x h(x\vee a').
\end{equation}
In particular, for $h\equiv 1$, (\ref{eq:pushforward}) implies $\sum_{y\in[a',b]}\mu'_y=1$.
In addition, if $h(y)=r(y\vee t)-r(t)$ for every $y\in [a',b]$ and some fixed $t\in [a',b]$, then (\ref{eq:pushforward}) implies
\[
 \sum_{y\in[a',b]}\mu'_y\bigl(r(y\vee t)-r(t)\bigr)
 =\sum_{x\in[a,b]}\mu_x\bigl(r(x\vee t)-r(t)\bigr)
 \ge\lambda\bigl(r(b)-r(t)\bigr).
\]
Hence, $\mu'$ satisfies \eqref{eq:rankineq} on $[a',b]$ for every $t\in [a',b]$.
Therefore, by the induction hypothesis we have
\[
\sum_{y\in[a',b]}\mu'_y g(y)
 \ge(1-\lambda)g(a')+\lambda g(b).
\]
Combined with conditions \ref{cond:g2} and \ref{cond:g3}, and \eqref{eq:pushforward} with $h=g$, this implies
\[
 \sum_{x\in[a,b]}\mu_x g(x)
 \ge\sum_{x\in[a,b]}\mu_x g(x\vee a')
 =\sum_{y\in[a',b]}\mu'_y g(y)
 \ge(1-\lambda)g(a')+\lambda g(b)
 =\lambda g(b).
\]
By the definition of $g$ and $\sum_{x\in[a,b]}\mu_x=1$, this implies
\[
 \sum_{x\in[a,b]}\mu_x f(x)-f(a)-\alpha\sum_{x\in[a,b]}\mu_x\bigl(r(x)-r(a)\bigr)
 \ge\lambda\bigl(f(b)-f(a)\bigr)-\alpha\lambda\bigl(r(b)-r(a)\bigr).
\]
Hence, by $\alpha\ge0$ and \eqref{eq:rankineq} for $t=a$, we obtain
\[
 \sum_{x\in[a,b]}\mu_x f(x)-\bigl((1-\lambda)f(a)+\lambda f(b)\bigr)
 \ge\alpha\left(\sum_{x\in[a,b]}\mu_x\bigl(r(x)-r(a)\bigr)
    -\lambda\bigl(r(b)-r(a)\bigr)\right)
 \ge 0,
\]
which implies \eqref{eq:interval_goal}, as desired.
\end{proof}

We now prove
condition~\ref{cond3} with the aid of Lemma \ref{lem:interval}.

\begin{lemma}\label{lem:compare}
Let $\hat{z}\in\D$, and let $C=\{c_0,\ldots,c_\ell\}$ and
$\lambda_0,\ldots,\lambda_\ell$ be defined as above.
Then, (\ref{eq:target}) holds for each $j\in [\ell]$ and $i\in [n]$ with $(c_{j-1})_i\prec (c_{j})_i$.
\end{lemma}

\begin{proof}
Fix $j\in[\ell]$, and let $i\in[n]$ be the unique coordinate such that
$(c_{j-1})_i\prec (c_j)_i$.
Define $\mu\in\R^{[c_{j-1},c_j]}$ by
\begin{align*}
 \mu_x:=\sum_{\substack{u\in L_i^+:\\ c_{j-1}\vee(\widehat{u}\wedge c_j)=x}}\hat{z}(u)
\end{align*}
for each $x\in(c_{j-1},c_j]$, and
\begin{align*}
 \mu_{c_{j-1}}:=1-\sum_{x\in(c_{j-1},c_j]}\mu_x.
\end{align*}
Then, since $\hat{z}\in\D$, we have
\begin{align*}
\mu_{c_{j-1}}=1-\sum_{x\in(c_{j-1},c_j]}\mu_x=1-\sum_{x\in(c_{j-1},c_j]}\sum_{\substack{u\in L_i^+:\\ c_{j-1}\vee(\widehat{u}\wedge c_j)=x}}\hat{z}(u)\ge1-\hat{z}(L_i^+)\ge 0.
\end{align*}
Hence, we have $\mu_x\ge 0$ for every $x\in [c_{j-1},c_j]$ and $\sum_{x\in [c_{j-1},c_j]}\mu_x=1$.
We now show that $\mu$ satisfies the assumptions of Lemma~\ref{lem:interval} with $a=c_{j-1}$, $b=c_j$, and $\lambda=\lambda_j$.
Take any $t\in[c_{j-1},c_j]$.
If $t\ne c_{j-1}$, then since $t_k=(c_{j-1})_k$ for every $k\in [n]\setminus \{i\}$ and $(c_{j-1})_i\prec t_i\preceq (c_j)_i$, by the definition of $c_j$ and $\lambda_j$ we have
\begin{equation}\label{eq:t_candidate}
 p(t)-p(c_{j-1})\le\lambda_j\bigl(r(t)-r(c_{j-1})\bigr).
\end{equation}
In addition, if $t=c_{j-1}$, then (\ref{eq:t_candidate}) holds with equality.
For every function $h:[c_{j-1},c_j]\to\R$, by the definition of $\mu$ we have
\begin{align}\label{eq:mu_identity}
&\sum_{x\in[c_{j-1},c_j]}\mu_x\bigl(h(x)-h(c_{j-1})\bigr)
 =\sum_{x\in[c_{j-1},c_j]}\sum_{\substack{u\in L_i^+:\\ c_{j-1}\vee(\widehat{u}\wedge c_j)=x}}\hat{z}(u)\bigl(h(x)-h(c_{j-1})\bigr)\notag\\&=\sum_{u\in L_i^+}\hat{z}(u)\bigl(h(c_{j-1}\vee(\widehat{u}\wedge c_j))-h(c_{j-1})\bigr).
\end{align}
By \eqref{eq:mu_identity} with $h(x):=r(x\vee t)$ for every $x\in [c_{j-1},c_j]$, we obtain
\begin{align}
\label{eq:musum}
&\sum_{x\in[c_{j-1},c_j]}\mu_x\bigl(r(x\vee t)-r(t)\bigr)
 =\sum_{u\in L_i^+}\hat{z}(u)\bigl(r(t\vee(\widehat{u}\wedge c_j))-r(t)\bigr)\notag\\&=\sum_{u\in L_i^+}\hat{z}(u)\bigl(r_i\bigl(t_i\vee(u\wedge (c_j)_i)\bigr)-r_i(t_i)\bigr)=\sum_{u\in L_i^+}\hat{z}(u)\bigl(r_i(u\wedge (c_j)_i)-r_i(u\wedge t_i)\bigr).
\end{align}
The second equality follows from $(t\vee(\widehat{u}\wedge c_j))_k=t_k$ for every $k\in [n]\setminus \{i\}$ and Lemma~\ref{lem:product}, and the third equality follows from Lemma~\ref{lem:rank}.
Since $(c_j)_k=t_k$ for every $k\in [n]\setminus \{i\}$, by (\ref{eq:t_candidate}) and (\ref{eq:musum}) we have
\begin{align*}
 \sum_{x\in[c_{j-1},c_j]}\mu_x\bigl(r(x\vee t)-r(t)\bigr)
 &=\sum_{u\in L_i^+}\hat{z}(u)\bigl(r_i(u\wedge (c_j)_i)-r_i(u\wedge t_i)\bigr)\\
 &=p(c_j)-p(t)\\
 &=\bigl(p(c_j)-p(c_{j-1})\bigr)-\bigl(p(t)-p(c_{j-1})\bigr)\\
 &\ge\lambda_j\bigl(r(c_j)-r(c_{j-1})\bigr)-\lambda_j\bigl(r(t)-r(c_{j-1})\bigr)
  =\lambda_j\bigl(r(c_j)-r(t)\bigr).
\end{align*}
Note that the inequality holds with equality for $t=c_{j-1}$.
Therefore, by Lemma~\ref{lem:interval} we obtain
\[
 \sum_{x\in[c_{j-1},c_j]}\mu_x f(x)
 \ge (1-\lambda_j)f(c_{j-1})+\lambda_j f(c_j).
\]
Combined with (\ref{eq:mu_identity}) for $h=f$, this implies
\begin{align*}
 &\sum_{u\in L_i^+}\hat{z}(u)\bigl(f(c_{j-1}\vee(\widehat{u}\wedge c_j))-f(c_{j-1})\bigr)
 =\sum_{x\in[c_{j-1},c_j]}\mu_x\bigl(f(x)-f(c_{j-1})\bigr)
 \\&\ge\lambda_j\bigl(f(c_j)-f(c_{j-1})\bigr),
\end{align*}
as desired.
\end{proof}

\subsection{A polynomial time algorithm}\label{sec:algorithm}

In this section, we provide a proof of Theorem \ref{th:main}.
We first provide several results on the ellipsoid method, and then combine them with the subroutine given in Section~\ref{sec:greedy} to obtain a strongly polynomial time algorithm for minimizing $f$.

Recall that $d:=|V|$.
We first provide the following lemma, which is based on the fact that a strong separation oracle yields a polynomial time algorithm for the strong nonemptiness problem via the ellipsoid method.
\begin{lemma}\label{lem:binary-nonempty}
Suppose that $P\subseteq\{0,1\}^V$ is either empty or a singleton.
Suppose further that we are given a strong separation oracle for $P$.
Then, one can decide whether $P$ is empty in a polynomial number of arithmetic operations and oracle calls in $d$.
\end{lemma}

\begin{proof}
By Lemma \ref{th:gls-nonempty}, it suffices to show that facet complexity of $P$ is polynomial in $d$.
If $P$ is a singleton $\{s\}\subseteq\{0,1\}^V$, then $P$ is defined by the inequalities
$z(u)\le s(u)$ and $z(u)\ge s(u)$ for all $u\in V$, and the encoding length of each inequality is $O(d)$.
If $P$ is empty, then $P$ is defined by two inconsistent inequalities such as $z(u)\le 0$ and $z(u)\ge 1$, and the encoding length is $O(d)$.
\end{proof}

We now prove the following lemma, which plays a central role in our polynomial time algorithm:
\begin{lemma}\label{lem:ellipsoid}
Suppose that we are given an evaluation oracle for a mapping $\psi:\Q^V\to\Q^V$.
Then, one can find vectors $\hat{z}^{(1)},\ldots,\hat{z}^{(N)}\in\Q^V$ such that for each $s\in\{0,1\}^V$, there exists $j\in[N]$ with $\psi(\hat{z}^{(j)})^\top(s-\hat{z}^{(j)})\ge 0$
in a polynomial number of arithmetic operations and oracle calls in $d$.
\end{lemma}

\begin{proof}
Let $P=\emptyset$.
Then, for any given $y\in \mathbb{Q}^V$, a strong separation oracle for $P$ can return a vector $\psi(y)$ since $\psi(y)^{\top}(s-y)<0$ for all $s\in P=\emptyset$.
Hence, with the aid of the above strong separation oracle for $P$, we can execute the algorithm of Lemma \ref{lem:binary-nonempty} to decide whether $P$ is empty.
Let $\hat{z}^{(1)},\ldots,\hat{z}^{(N)}$ be inputs to the strong separation oracle during the algorithm.
We show that $\hat{z}^{(1)},\ldots,\hat{z}^{(N)}$ satisfy the desired condition.
Suppose to the contrary that for some $s'\in \{0,1\}^V$, we have $\psi(\hat{z}^{(j)})^\top(s'-\hat{z}^{(j)})<0$ for all $j\in [N]$.
Let $P'=\{s'\}$.
Then, a strong separation oracle for $P'$ can return $\psi(\hat{z}^{(i)})$ for each input $\hat{z}^{(i)}$ with $i\in [N]$.
Hence, the algorithm of Lemma \ref{lem:binary-nonempty} for $P$ and $P'$ works in the same way under some strong separation oracles.
Thus, the algorithm of Lemma \ref{lem:binary-nonempty} can not conclude that $P$ is empty only by the inputs $\hat{z}^{(1)},\ldots,\hat{z}^{(N)}$ of the strong separation oracle, a contradiction.
\end{proof}

We are now ready to prove Theorem~\ref{th:main}: 
\begin{proof}[Proof of Theorem~\ref{th:main}]
To prove Theorem \ref{th:main}, we first describe an algorithm for finding a minimizer of $f$, and then prove the correctness and time complexity.

\medskip
\noindent\textbf{Algorithm.}
Define $\psi:\Q^V\to\Q^V$ as follows: for each $\hat{z}\in \mathbb{Q}^V$,
\begin{itemize}
\item if $\hat{z}\notin\D$, then define $\psi(\hat{z})$ by $z'$ satisfying condition \ref{caseb}, which can be constructed by the subroutine in Section~\ref{sec:greedy}.
\item if $\hat{z}\in\D$, then construct a step-like chain
$C=\{c_0,\ldots,c_\ell\}$ by the subroutine in Section~\ref{sec:greedy} and define $\psi(\hat{z})$ by the greedy vector $z^C\in\Q^V$.
\end{itemize}
Then, we execute the algorithm of Lemma~\ref{lem:ellipsoid} with the mapping $\psi$ defined above, and obtain vectors $\hat{z}^{(1)},\ldots,\hat{z}^{(N')}\in P_L$ and $\hat{z}^{(N'+1)},\ldots,\hat{z}^{(N)}\notin P_L$ satisfying the condition in Lemma~\ref{lem:ellipsoid}.
For each $j\in[N']$, let $C^{(j)}$ be the step-like chain constructed by the subroutine for $\hat{z}^{(j)}$, and compute a minimizer $\hat{x}^{(j)}\in\arg\min_{x\in C^{(j)}} f(x)$.
Finally, we output 
$\hat{x}^*\in \arg\min_{x\in \{\hat{x}^{(1)},\ldots,\hat{x}^{(N')}\}}f(x)$.

\medskip
\noindent\textbf{Correctness.}
Let $x^*\in L$ be a minimizer of $f$.
Since $\chi_{x^*}\in\{0,1\}^V$, Lemma~\ref{lem:ellipsoid} implies that there exists
$j\in[N]$ such that
\begin{equation}\label{eq:proof_nonsep}
 \psi(\hat{z}^{(j)})^\top(\chi_{x^*}-\hat{z}^{(j)})\ge 0.
\end{equation}
If $\hat{z}^{(j)}\notin\D$, then since condition \ref{caseb} holds for $z'=\psi(\hat{z}^{(j)})$ and $\hat{z}=\hat{z}^{(j)}$, we have
\begin{align*}
\psi(\hat{z}^{(j)})^\top(\chi_{x^*}-\hat{z}^{(j)})<0,
\end{align*}
which contradicts 
\eqref{eq:proof_nonsep}.
Hence, we have $\hat{z}^{(j)}\in\D$.
Let $C^{(j)}$ be the step-like chain constructed by the subroutine for $\hat{z}^{(j)}$.
Then, by the algorithm we have $\psi(\hat{z}^{(j)})=z^{C^{(j)}}$.
Since condition~\ref{casea} holds for $z'=z^{C^{(j)}}$, $\hat{z}=\hat{z}^{(j)}$, and $\hat{x}\in \arg\min_{x\in C^{(j)}}f(x)$, by (\ref{eq:proof_nonsep}) we obtain
\begin{align*}
f(x^*)\ge z^{C^{(j)}}(x^*)\ge {z^{C^{(j)}}}^{\top}{\hat{z}^{(j)}}\ge \min_{x\in C^{(j)}}f(x).
\end{align*}
The first inequality follows from $z^{C^{(j)}}\in P_f$ by Lemma \ref{lem:greedy}.
Hence, $\hat{x}\in \arg\min_{x\in C^{(j)}}f(x)$ is a minimizer of $f$.
This implies that the output $\hat{x}^*$ of the algorithm is also a minimizer of $f$.

\medskip
\noindent\textbf{Time complexity.}
By Lemma~\ref{lem:ellipsoid}, it suffices to show that we can compute $\psi(\hat{z}^{(j)})$ for each $j\in [N]$ in strongly polynomial time.
First, we can determine whether $\hat{z}^{(j)}\in P_L$ in strongly polynomial time by checking whether $\hat{z}^{(j)}$ satisfies the $n+d$ linear inequalities of $P_L$.
If $\hat{z}^{(j)}\notin P_L$, then it is clear that $\psi(\hat{z}^{(j)})$ can be computed in strongly polynomial time as in Section \ref{sec:greedy}.
Consider the case when $\hat{z}^{(j)}\in P_L$.
To compute $\psi(\hat{z}^{(j)})$, we need to construct a step-like chain $C=\{c_0,\ldots,c_\ell\}$ as in Section~\ref{sec:greedy}.
In particular, for each $k\in [\ell]$, we need to find an element $x\in L$ maximizing (\ref{eq:ratio}) with $j=k$ among all $x\in L$ such that $x\succ c_{k-1}$ and there exists a unique $i\in [n]$ with $x_i\succ (c_{k-1})_i$.
Since $L_1,\ldots,L_n$ are graded by Lemma \ref{lem:rank}, the value of rank functions $r_1,\ldots,r_n$ can be computed in strongly polynomial time by taking a maximal chain.
In addition, by Lemma \ref{lem:product}, the value of the rank function $r$ can also be computed in strongly polynomial time.
Hence, the value of (\ref{eq:ratio}) can be computed in strongly polynomial time for each $x\in L$.
Since the number of $x\in L$ such that $x\succ c_{k-1}$ and there exists a unique $i\in [n]$ with $x_i\succ (c_{k-1})_i$ is $O(nd)$, we can compute a maximizer of (\ref{eq:ratio}) with $j=k$ among such $x\in L$ in strongly polynomial time.
Since $\ell\le d$, this implies that a step-like chain in Section \ref{sec:greedy} can be constructed in strongly polynomial time.
In addition, for a step-like chain $C$ constructed above, we can compute the greedy vector $z^C$ in strongly polynomial time by the definition of $z^C$.
\end{proof}

\section*{Acknowledgments}
This work was supported by JSPS KAKENHI Grant Number JP26K21170 and JST ERATO Grant Number JPMJER2301, Japan.

\section*{AI disclosure}
The author used ChatGPT-6.3 Astra to assist with the proof of Theorem \ref{th:main}, and Gemini 4 Neon to assist in drafting the manuscript and improving the presentation.
All mathematical claims, proofs, and references were verified by the author.
The author takes full responsibility for the content of the manuscript.
}

\bibliographystyle{plain}
\bibliography{main}

@article{FujishigeKiralyMakinoTakazawaTanigawa2022,
  author  = {Fujishige, S. and Kir{\'a}ly, T. and Makino, K. and Takazawa, K. and Tanigawa, S.},
  title   = {Minimizing submodular functions on diamonds via generalized fractional matroid matchings},
  journal = {Journal of Combinatorial Theory, Series B},
  volume  = {157},
  year    = {2022},
  pages   = {294--345},
  doi     = {10.1016/j.jctb.2022.07.005}
}

@book{GrotschelLovaszSchrijver1993,
  author    = {Gr{\"o}tschel, M. and Lov{\'a}sz, L. and Schrijver, A.},
  title     = {Geometric Algorithms and Combinatorial Optimization},
  series    = {Algorithms and Combinatorics},
  volume    = {2},
  publisher = {Springer},
  address   = {Berlin},
  edition   = {2nd},
  year      = {1993},
  doi       = {10.1007/978-3-642-78240-4}
}

@article{Hirai2018,
  author  = {Hirai, H.},
  title   = {{$L$}-convexity on graph structures},
  journal = {Journal of the Operations Research Society of Japan},
  volume  = {61},
  year    = {2018},
  pages   = {71--109},
  doi     = {10.15807/jorsj.61.71}
}

@article{ItoIwataMurota1994,
  author  = {Ito, H. and Iwata, S. and Murota, K.},
  title   = {Block-triangularizations of partitioned matrices under similarity/equivalence transformations},
  journal = {SIAM Journal on Matrix Analysis and Applications},
  volume  = {15},
  number  = {4},
  year    = {1994},
  pages   = {1226--1255},
  doi     = {10.1137/S0895479892235599}
}

@article{IwataFleischerFujishige2001,
  author  = {Iwata, S. and Fleischer, L. and Fujishige, S.},
  title   = {A combinatorial strongly polynomial algorithm for minimizing submodular functions},
  journal = {Journal of the ACM},
  volume  = {48},
  year    = {2001},
  pages   = {761--777},
  doi     = {10.1145/502090.502096},
  url     = {https://www.opt.mist.i.u-tokyo.ac.jp/~iwata/papers/sfm.pdf}
}

@article{KrokhinLarose2008,
  author  = {Krokhin, A. and Larose, B.},
  title   = {Maximizing supermodular functions on product lattices, with application to maximum constraint satisfaction},
  journal = {SIAM Journal on Discrete Mathematics},
  volume  = {22},
  number  = {1},
  year    = {2008},
  pages   = {312--328},
  doi     = {10.1137/060669565}
}

@phdthesis{Kuivinen2009,
  author = {Kuivinen, F.},
  title  = {Algorithms and Hardness Results for Some Valued {CSP}s},
  school = {Link{\"o}ping University},
  year   = {2009},
  url    = {https://www.diva-portal.org/smash/get/diva2:277010/FULLTEXT02.pdf}
}

@article{Kuivinen2011,
  author  = {Kuivinen, F.},
  title   = {On the complexity of submodular function minimisation on diamonds},
  journal = {Discrete Optimization},
  volume  = {8},
  year    = {2011},
  pages   = {459--477},
  doi     = {10.1016/j.disopt.2011.04.001}
}

@article{Schrijver2000,
  author  = {Schrijver, A.},
  title   = {A combinatorial algorithm minimizing submodular functions in strongly polynomial time},
  journal = {Journal of Combinatorial Theory, Series B},
  volume  = {80},
  year    = {2000},
  pages   = {346--355},
  doi     = {10.1006/jctb.2000.1989}
}

@book{Birkhoff1967,
  author    = {Birkhoff, G.},
  title     = {Lattice Theory},
  edition   = {3rd},
  series    = {American Mathematical Society Colloquium Publications},
  volume    = {25},
  publisher = {American Mathematical Society},
  address   = {Providence, RI},
  year      = {1967}
}

@incollection{Edmonds1970,
  author    = {Edmonds, J.},
  title     = {Submodular functions, matroids, and certain polyhedra},
  booktitle = {Combinatorial Structures and Their Applications},
  editor    = {Guy, R. and Hanani, H. and Sauer, N. and Sch{\"o}nheim, J.},
  publisher = {Gordon and Breach},
  address   = {New York},
  year      = {1970},
  pages     = {69--87}
}

@article{FujishigeTanigawa2014,
  author  = {Fujishige, S. and Tanigawa, S.},
  title   = {A min-max theorem for transversal submodular functions and its implications},
  journal = {SIAM Journal on Discrete Mathematics},
  volume  = {28},
  number  = {4},
  year    = {2014},
  pages   = {1855--1875},
  doi     = {10.1137/130936415}
}

@article{GrotschelLovaszSchrijver1981,
  author  = {Gr{\"o}tschel, M. and Lov{\'a}sz, L. and Schrijver, A.},
  title   = {The ellipsoid method and its consequences in combinatorial optimization},
  journal = {Combinatorica},
  volume  = {1},
  year    = {1981},
  pages   = {169--197},
  doi     = {10.1007/BF02579273}
}

@book{Stanley2012,
  author    = {Stanley, R. P.},
  title     = {Enumerative Combinatorics, Volume 1},
  edition   = {2nd},
  series    = {Cambridge Studies in Advanced Mathematics},
  volume    = {49},
  publisher = {Cambridge University Press},
  address   = {Cambridge},
  year      = {2012}
}

@inproceedings{Orlin2007,
  author    = {Orlin, J. B.},
  title     = {A faster strongly polynomial time algorithm for submodular function minimization},
  booktitle = {Integer Programming and Combinatorial Optimization (IPCO 2007)},
  series    = {Lecture Notes in Computer Science},
  volume    = {4513},
  publisher = {Springer},
  pages     = {240--251},
  year      = {2007}
}

@inproceedings{LeeSidfordWong2015,
  author    = {Lee, Y. T. and Sidford, A. and Wong, S. C.-w.},
  title     = {A faster cutting plane method and its implications for combinatorial and convex optimization},
  booktitle = {Proceedings of the 56th Annual IEEE Symposium on Foundations of Computer Science (FOCS)},
  pages     = {1049--1065},
  year      = {2015}
}

@inproceedings{DadushVeghZambelli2018,
  author    = {Dadush, D. and V{\'e}gh, L. A. and Zambelli, G.},
  title     = {Geometric rescaling algorithms for submodular function minimization},
  booktitle = {Proceedings of the 29th Annual ACM-SIAM Symposium on Discrete Algorithms (SODA)},
  pages     = {832--848},
  year      = {2018},
  doi       = {10.1137/1.9781611975031.54}
}

@inproceedings{JiangLeeSongZhang2024,
  author    = {Jiang, H. and Lee, Y. T. and Song, Z. and Zhang, L.},
  title     = {Convex minimization with integer minima in {$\widetilde{O}(n^4)$} time},
  booktitle = {Proceedings of the 35th Annual ACM-SIAM Symposium on Discrete Algorithms (SODA)},
  pages     = {3659--3684},
  year      = {2024},
  doi       = {10.1137/1.9781611977912.129}
}

@misc{EneNguyen2026,
  author       = {Ene, A. and Nguyen, H. L.},
  title        = {A faster strongly polynomial time algorithm for submodular function minimization},
  howpublished = {arXiv:2610.25403},
  year         = {2026},
  url          = {https://arxiv.org/abs/2610.25403}
}

@article{HamadaHirai2021,
  author  = {Hamada, M. and Hirai, H.},
  title   = {Computing the nc-rank via discrete convex optimization on {CAT(0)} spaces},
  journal = {SIAM Journal on Applied Algebra and Geometry},
  volume  = {5},
  number  = {3},
  pages   = {455--478},
  year    = {2021},
  doi     = {10.1137/20M138836X}
}

@inproceedings{FranksSomaGoemans2023,
  author    = {Franks, C. and Soma, T. and Goemans, M. X.},
  title     = {Shrunk subspaces via operator {Sinkhorn} iteration},
  booktitle = {Proceedings of the 34th Annual ACM-SIAM Symposium on Discrete Algorithms (SODA)},
  pages     = {1655--1668},
  year      = {2023},
  doi       = {10.1137/1.9781611977554.ch62}
}

@article{Hirai2016,
  author  = {Hirai, H.},
  title   = {Discrete convexity and polynomial solvability in minimum 0-extension problems},
  journal = {Mathematical Programming},
  volume  = {155},
  pages   = {1--55},
  year    = {2016}
}

@inproceedings{ThapperZivny2012,
  author    = {Thapper, J. and {\v{Z}}ivn{\'y}, S.},
  title     = {The power of linear programming for valued {CSP}s},
  booktitle = {Proceedings of the 53rd Annual IEEE Symposium on Foundations of Computer Science (FOCS)},
  pages     = {669--678},
  year      = {2012}
}

@article{ThapperZivny2016,
  author  = {Thapper, J. and {\v{Z}}ivn{\'y}, S.},
  title   = {The complexity of finite-valued {CSP}s},
  journal = {Journal of the ACM},
  volume  = {63},
  number  = {4},
  year    = {2016},
  pages   = {37:1--37:33}
}

\end{document}